# A UNIFIED THEORY OF VITALITY AND INTELLIGENCE ACROSS CONTEXTS AND SCALES

*Nevio Dubbini, Miningful srls, Pisa, Italy, neviod@miningfulstudio.eu*

## ABSTRACT

The characterization of life and intelligence across levels of biological organization remains an open problem in theoretical biology, particularly for borderline cases and systems exhibiting distributed reproductive and adaptive mechanisms. This work introduces a unified theoretical framework in which life is characterized through the reproductive potential of a species within a given context, and intelligence through the mechanisms and strategies by which this potential is realized, maintained or enhanced. Based on three fundamental concepts (entity, species and context), the framework introduces the degree of vitality as a gradual, context-dependent characterization of reproductive potential. Reproduction is interpreted in a generalized sense, encompassing collective, externally mediated and distributed processes. Comparative examples involve biological organisms, collective systems and non-biological entities. The framework provides conceptual foundations for qualitative and ordinal comparisons of reproductive potential, its experimental investigation and subsequent quantitative formalization. Its substrate-independent character has implications for the recognition of unfamiliar forms of life and intelligence, synthetic biology, artificial life and astrobiology.

# 1. INTRODUCTION

The characterization of living systems represents a foundational problem in theoretical biology. Viruses, sterile organisms, symbiotic associations and multicellular collectives illustrate some of the difficulties encountered when life is characterized exclusively through the properties of individual entities. Reproductive processes may depend on interactions among multiple organisms, on mechanisms situated at different levels of biological organization, or on environmental structures that extend beyond the boundaries of the entities considered. Similarly, adaptive and cognitive capacities may emerge from distributed interactions rather than from the properties of individual organisms considered in isolation. These observations motivate the development of a theoretical framework that, rather than identifying life through a predetermined set of material or organizational characteristics, investigates the potential of a species to reproduce its entities within a specified context. Intelligence is investigated in relation to the mechanisms and strategies through which this reproductive potential is realized, maintained or enhanced.

The principal contribution of this work is the introduction of a unified theoretical framework that reconceptualizes vitality and intelligence as complementary manifestations of a single underlying principle: the reproductive potential of a species within a context. The identification of a single underlying principle does not imply that reproductive potential can be adequately characterized through a single observable variable or numerical quantity. Its characterization may require the investigation of multiple, potentially interdependent and conflicting dimensions of reproductive organization. Three fundamental concepts - i.e. entity, species and context - establish the reference framework for these investigations. The concept of degree of vitality is subsequently introduced to characterize reproductive potential as a gradual and context-dependent property. The methodology adopted is theoretical and primarily deductive. The proposed definitions are developed through their conceptual consequences, examined through comparative examples and critically discussed in relation to existing biological and interdisciplinary frameworks. The framework is deliberately substrate-independent: this allows its applicability to be investigated beyond conventional biological systems, including artificial, computational and other physical systems.

The present work is conceived as a foundational conceptual investigation aimed at establishing the objects, relationships and levels of organization relevant to the characterization of vitality and intelligence. Reproductive rate, persistence, adaptability, reproductive autonomy and the capacity to extend reproductive activity to new environments represent distinct and potentially conflicting aspects of reproductive organization. Their relative significance and mutual relationships may depend substantially on the entities, species, contexts and spatial and temporal scales under investigation. Introducing a universal numerical measure before clarifying these relationships could therefore impose assumptions concerning the selection and aggregation of variables whose scientific relevance has not yet been established.

The identification of the fundamental objects of investigation and their relationships is consequently regarded as a necessary conceptual step toward subsequent formalization. This approach does not preclude empirical investigation. Qualitative and, under specified conditions, ordinal comparisons of reproductive potential, together with experimental investigations involving controlled modifications of the context, provide possible pathways toward the empirical assessment of the proposed framework. The present work addresses the following questions:

1. Can life be characterized through a single underlying principle rather than through a predetermined set of properties associated with living organisms?
2. Can life be understood as a gradual and context-dependent property of a species rather than as a binary and intrinsic property of individual entities?
3. Can intelligence be characterized independently of specific cognitive abilities, organizational complexity or material substrates?
4. Can life and intelligence be understood not as distinct phenomena, but as complementary aspects of the same fundamental phenomenon?
5. Could such a theoretical reconceptualization provide a basis for recognizing manifestations of life and intelligence that remain unrecognized within prevailing scientific frameworks?

These questions motivate the development of a unified, context-dependent and substrate-independent theory of vitality and intelligence. The following two sections present an overview of existing theories on life and intelligence, using current terminology, while the terminology and concepts specific to this work will be introduced in later sections.

## 1.1 Theories of life

According to the current generally accepted view, life is a property that differentiates certain physical entities from others. From an empirical perspective, entities classified as living share a set of properties that distinguish them from inanimate matter. Living entities generally demonstrate metabolic processes, growth, reproduction, and eventual death. They respond to their environment, exhibit movement, possess complex functional structures, and exhibit inheritable variability. Populations may evolve over successive generations through changes in heritable variation. Under particular environmental conditions, natural selection may favor traits that enhance reproductive success. When such properties were once present but have subsequently ceased, the phenomenon is termed death, defined as the irreversible cessation of vital functions in an entity.

In (Trifonov 2011), 123 life definitions are reported. The prevailing approach appears to define life by listing the properties it is expected to exhibit (Nealson and Conrad 1999; Jeuken 1975; Koshland 2002). Such properties typically include: homeostasis, i.e. the ability to regulate the internal environment to maintain a constant state; a structure composed of one or more cells, which are considered the fundamental units of life; metabolism, i.e. the ability to operate energy transformations, required to maintain homeostasis and to carry out other vital processes; growth, i.e. an increase in size in all its parts, as opposed to a simple accumulation of matter;

adaptation, i.e. the ability to change over time in response to the environment, also important for an evolutionary process; response to external stimuli, that may range from the contraction of a unicellular organism induced by external chemicals to complex reactions involving all the senses of multicellular organisms, often expressed by a movement; reproduction, i.e. the ability to generate new organisms (sexually or asexually).

Historically, the earliest attempt to define life can be traced to animism, which attributes life to the emanation of a *vital principle*: the soul. Aristotle offered a remarkable elaboration of this concept, positing that the soul is the cause of life, as it represents the coordinated exercise of all the body's capacities to act. The soul represents to life what the sight represents to the eye: the soul is both the set of functions and their unified execution. Within this framework, defining life was considered paradigmatic and posed no significant challenge. In contrast, philosophers of the Democritus school, who sought to explain all phenomena through the fundamental principle of the atom, encountered difficulties reconciling the atom's nature with what we now recognize as biological phenomena. The opposing perspective to animism is *mechanism*, most prominently represented by Descartes. This view holds that life consists solely of mechanical functions, with living beings understood as highly intricate machines. For Descartes, the question of defining life is thus resolved within the framework of the mechanical interactions of matter. An interesting idea introduced by the materialist approach emphasizes the significance of organizing parts to produce collective properties. This idea, elaborated by Kant in his "Critique of Judgment", offers a definition of life centered on the *highly organized characteristics* of living entities, which he termed "organisms." In his theory, an organized being is equivalent to a being with a natural purpose: a living entity in which each part functions simultaneously as a means, a cause, and an end for the other parts. Kant's theories profoundly influenced 20th- and 21st-century biology, which largely adopted the equation "living being = organism" (Gayon 2010).

Biology as a science brought a substantially different approach, in which the cell is taken as the fundamental unit of life. According to this view, the activity of a living entity depends on the overall activity of its cells, which contain hereditary information that is transmitted through the genetic code during the process of cell reproduction.

In the biophysical domain, living entities are frequently defined as systems with (physical) boundaries that exchange matter with their external environment while maintaining their overall properties, at least for a certain period of time. This definition, however, gives rise to ambiguous cases. For instance, certain seeds and spores capable of halting their metabolism at low temperatures for hundreds of years might be considered borderline examples of living entities. Conversely, a flame could also fit within this definition: it possesses a well-defined boundary and "metabolizes" external oxygen to sustain itself.

By adopting a physiological view, a living system has functionalities that allow it to feed, metabolize, expel waste materials, breathe, move, grow, reproduce and respond to external stimuli. The main criticism of such an approach is that, if we accept all these functionalities as necessary, many living organisms would not be classified as such. On the other hand, if we accept that a living being has only some of the above properties, many man-made machines would be considered as living entities.

According to a biochemical approach, a living being contains reproducible hereditary information, e.g. encoded in nucleic acid molecules, and possesses a metabolism, regulated by controlling chemical reactions by means of enzymes. This approach is also subject to counterexamples, such as RNA molecules, which can reproduce and mutate. However, one of the main criticisms of this approach concerns the fact that, if researchers were able to construct or obtain a system with all the functionalities required for a living being, such a system could not be considered living if it were not based on the specific molecules mentioned.

Following a genetic view, a living entity is a system capable of evolution through natural selection. Such a definition places great importance on reproductive capacity. Shouldn't a mule (which cannot reproduce), for example, be considered a living being? Many hybrid mammals and plants that are no longer in conditions to reproduce fall outside this definition. This definition does not exclude synthetic reproduction. Artificial systems capable of reproduction with heritable variation and differential reproductive success could, in principle, satisfy a substrate-independent evolutionary criterion of life.

In *What Is Life?*, (Schrödinger 1944) examines how living organisms maintain highly organized structures despite the thermodynamic tendency of isolated systems toward equilibrium. Living organisms are open systems that exchange matter and energy with their surroundings. They can maintain internal organization through processes consistent with the production and export of entropy. From this perspective, living organisms may be investigated as systems maintained away from thermodynamic equilibrium.

A number of other theories have also been developed. According to (Rosen 1991), once a component of a system has been defined as an organizational unit having a certain function, the fundamental difference between living systems and non-living ones can be identified in the "non-divisibility of the components in an organism". In (Morowitz 1992), it is argued that life should be regarded as a property of an ecological system rather than of individual organisms or species. According to this perspective, the interactions among components within the system are central to understanding the systemic, order-generating behaviors characteristic of life and ecosystems. Other definitions of life adopt a systemic perspective, viewing living entities as self-organizing and autopoietic systems. Autopoiesis refers to an organizational network of processes through which a system continuously produces and maintains the components and relations constituting its own organization (Maturana and Varela 1980; Thompson 2007). Autopoietic self-production must be distinguished from the generation of additional individual systems. A biological cell is a prime example of an autopoietic system: using an external flow of energy and molecules, it produces the components necessary to sustain its organized structure. In contrast, *allopoietic* systems cannot sustain or reproduce themselves autonomously. An automobile factory exemplifies such a system: it transforms raw materials into cars, which are distinct, organized structures but separate from the system that created them. Autopoietic systems, on the other hand, exist within their environment, engaging in dynamic exchanges that can be interpreted as a rudimentary form of cognition. Another approach considers life as an emergent property of complex systems (Weber 2010). According to this perspective, the properties associated with living systems do not reside in their individual components, but emerge from the organization and interactions among them. Complex systems maintained far from thermodynamic equilibrium can develop forms of self-organization in which matter and energy flows sustain increasingly structured and functional configurations. In this framework, living entities can be regarded as bounded systems of mutually interacting and autocatalytic processes, capable of maintaining their organization while exchanging matter and energy with the environment. Reproduction alone is therefore insufficient to characterize life: the emergence of functions, information, agency, growth and evolutionary capacity must be considered as part of the same organized system.

An influential attempt to combine organizational and evolutionary criteria is proposed by (Ruiz-Mirazo et al. 2004). In their framework, autonomy refers to the ability of an individual system to produce and maintain itself through an internally organized network of processes, whereas open-ended evolution concerns the historical and collective dynamics through which populations can generate new forms and increasing complexity. Their proposal treats life as a phenomenon that cannot be characterized exclusively at the level of the individual entity: the organization of the individual and its participation in an evolutionary network must be considered together.

A different perspective is proposed by (Dupré and O’Malley 2009), who reconsider the distinction between living and non-living entities through the interaction between lineage and metabolism. Their central idea is that life emerges when lineage-forming entities participate collectively in metabolically integrated systems. This distinction becomes particularly important in borderline cases such as viruses, prions, organelles and symbiotic systems, for which reproduction, autonomy and metabolism do not necessarily coincide within the same entity. A living system may therefore consist of components belonging to different lineages whose interactions form a functional metabolic whole.

An information-based approach is developed by (Walker and Davies 2013), who propose that the origin of life may correspond to a transition in the causal organization of physical systems. According to their hypothesis, what distinguishes living systems is the acquisition by information of a direct and context-dependent causal role over the matter in which it is instantiated. In living systems, higher-level informational structures can constrain and regulate lower-level physical processes, producing a form of top-down causation that is characteristic of biological organization.

A deliberately more general and substrate-independent perspective is proposed by (Bartlett and Wong 2020), who introduce the term “lyfe” to distinguish a universal concept of the living state, through four fundamental processes: dissipation, autocatalysis, homeostasis and learning. Terrestrial life is regarded as one particular realization of this broader class, based on a specific molecular and biochemical organization. The distinction is motivated primarily by astrobiology, where an excessively Earth-centered definition could prevent the recognition of systems that display the fundamental organization of life while relying on very different physical or chemical substrates. A complementary and more operational perspective is offered in (Kriebisch et al. 2025), where the authors identify as a central goal the construction of a self-sustaining chemical system from non-living matter that is capable of replication, mutation and open-ended evolution.

Interestingly, the authors also raise the possibility of a gradual increase in “liveness,” which could in principle be evaluated through quantitative measures.

Recent advancements in theoretical physics and chemistry have challenged the binary definitions of life.

Assembly Theory (Sharma et al. 2023) proposes a framework for investigating selection and evolutionary organization through the construction complexity and abundance of identifiable objects. The assembly index characterizes the minimum number of operations required to construct an object under specified assembly rules, while copy numbers provide complementary information about the recurrent generation of objects. Their combination has been proposed as a means of identifying signatures of selection independently of conventional biological classifications. The interpretation of these quantities as indicators of biological organization or unfamiliar manifestations of life remains an active subject of investigation and debate. Recent criticism argues that its assembly index is closely related to established statistical compression and algorithmic-complexity methods and questions whether it provides a criterion for distinguishing living from non-living systems (Uthamacumaran et al. 2024). Related experimental investigations by (Marshall et al. 2021) explore the use of molecular assembly complexity in the identification of potential biosignatures.

The difficulty of establishing a universally applicable definition of life has been extensively discussed in the literature. (Cleland and Chyba 2002) argue that the persistent difficulties encountered by attempts to define life may reflect the absence of a sufficiently general scientific theory of living phenomena. (Bedau 1998) investigated four fundamental problems concerning the nature of life: the relationship between different levels of biological organization, the existence of a continuum between life and non-life, the relative importance of material composition and organizational form, and the intrinsic relationship between life and mind. The possibility of characterizing intermediate forms between living and non-living matter was further investigated by (Malaterre 2010), who introduced the concept of lifeness signatures to describe systems exhibiting different combinations of functions associated with life. (Malaterre and Chartier 2021) develop this gradualist perspective further through an empirical investigation of the properties attributed to biological and biochemical entities in the scientific literature. The resulting multidimensional lifeness space allows comparisons among entities that cannot be adequately characterized through a binary classification. (Malaterre 2024) examines the scientific motivations underlying both categorical and gradualist interpretations of life, highlighting the significance of intermediate systems. While recognizing that the apparent boundary between life and non-life becomes increasingly problematic as the diversity of investigated systems increases, he leaves open the possibility that a more fundamental threshold could emerge at a finer level of scientific description.

(Chodasewicz 2014) investigates the relationship between reproduction, evolution, and the definition of life. He emphasizes that evolutionary characteristics pertain primarily to populations and make it possible to account for sterile organisms, which remain living despite their inability to reproduce. The distinction between autonomous and externally supported reproduction is addressed by (Godfrey-Smith 2009), who differentiates between simple, collective, and scaffolded reproduction. Scaffolded reproducers depend on external structures that supply essential components of the reproductive process, as occurs in viruses and chromosomes. A further generalization of the concept of reproduction is proposed by (Charbonneau 2014), who challenges the assumption that evolution by natural selection necessarily requires the formation of parent-offspring lineages. By distinguishing multiplication and inheritance from their respective population-level functions, generation and memory, he argues that these functions may be realized through processes that do not involve direct reproductive relationships between individual entities. This distinction is particularly relevant to attempts to characterize reproductive and evolutionary phenomena independently of their conventional biological realization. A related extension of the concept of heredity is developed by (Veigl et al. 2022), who introduce the concept of the reconstitutor as a generalized evolutionary unit of heredity. Rather than identifying hereditary continuity with the transmission of components along continuous lines of ancestry, their approach emphasizes the network of relationships among elements and processes responsible for the recurrent reconstruction of a particular phenotypic variant across generations. Examples involving microbiota and small regulatory RNAs illustrate how hereditary phenomena may arise through interactions among heterogeneous components without requiring all of them to belong to a continuous lineage. Their framework therefore distinguishes the stability of traits from the stability of lineages, providing a broader interpretation of the mechanisms through which biological characteristics are maintained and reconstituted over time. The proposed emphasis on reproductive potential is also related to the cybernetic conception of life developed by (Korzeniewski 2001, 2005). In this approach, the organization of living systems is characterized through regulatory feedback mechanisms that support a higher-level potential for expansion. Korzeniewski subsequently investigates how such an abstract organizational principle can account for the properties of actual biological systems, including dissipation, information storage, adaptation, and evolution. These approaches demonstrate that reproduction is neither necessarily an exclusively individual property nor an entirely autonomous process.

Evolutionary fitness characterizes the reproductive contribution of individuals, genotypes, or other biological units under specified environmental conditions. As discussed by (Orr 2009), different interpretations of fitness are employed depending on the level of analysis and the evolutionary processes under consideration. This distinction is particularly important because reproductive success within a particular environment does not necessarily imply reproductive success across different environments or over different temporal scales. (West et al. 2015) examine the conditions under which previously independent reproductive entities become integrated into higher-level biological individuals. Such transitions involve cooperation, specialization, mutual dependence, and the regulation of conflicts among constituent entities, demonstrating that reproductive organization can emerge at different hierarchical levels.

Artificial life provides an important research context for investigating whether the fundamental characteristics of life can be implemented independently of conventional biological substrates. (Lenski et al. 2003) demonstrate that computational systems capable of replication, mutation, and competition can evolve complex functional properties through selection. (Kriegman et al.

2021) provide an especially relevant experimental example through the demonstration of kinematic self-replication in synthetic multicellular assemblies. These systems produce functional copies by collecting and organizing dissociated cells from their surrounding environment, rather than through the conventional mechanisms of growth, budding, or biological reproduction. (Stepney 2025) examines the foundations of virtual artificial life and discusses the requirements for originating, detecting, and characterizing living systems within computational substrates. Her engineering-oriented framework distinguishes abstract requirements from their generic designs and concrete implementation mechanisms.

The approaches examined above identify several interconnected problems concerning the characterization of life: the identification of a fundamental underlying principle, the distinction between categorical and gradual properties, the identification of the relevant levels of biological organization, the role of reproductive autonomy and environmental dependence, and the possibility of substrate-independent characterizations. These considerations motivate the investigation of reproductive potential through a reference framework that explicitly distinguishes the entities whose reproduction is considered, the characteristics through which they are collectively identified, and the conditions and mechanisms through which their reproduction takes place.

## 1.2 Theories of intelligence

Intelligence generally refers to the ability to perceive, extract, deduce, infer information and apply it to adaptive behaviors within a specific environment or context. The diverse manifestations of intelligence suggest the existence of various types, which may not always coexist within the same entity and can even appear in contrast with one another.

While human intelligence remains the most extensively studied, significant research has also explored intelligence in animals (Gould and Gould 2012; Thorndike 1911) and even plants (Trewavas 2015). Artificial intelligence, by contrast, refers to the (supposed) intelligence attributed to machines, implemented through hardware, software, and robotic components (Turing 1950; Searle 1980).

In (Legg and Hutter 2007a), 70 different definitions of intelligence are quoted, including collective definitions, definitions from dictionaries, encyclopedias, groups, professional associations and individual experts. The different interpretations explore a wide range of skills and behaviors, which is quite obvious considering the fact that investigations into intelligence involve experts from different disciplines. The authors of (Legg and Hutter 2007a) identify some common characteristics among the proposed definitions. Intelligence is a property that an entity / agent has when interacting with the environment; is linked to the agent's ability to achieve and / or take advantage of specific objectives; depends on how the agent is able to adapt to different goals and environments. In (Gottfredson 1997) a group of 52 experts gave the following definition of intelligence: "Intelligence is a very general mental capability that, among other things, involves the ability to reason, plan, solve problems, think abstractly, comprehend complex ideas, learn quickly and learn from experience [...]."

One issue in directly defining intelligence is that intelligence is associated with the ability to better survive, but often indirectly. The most complex products of intelligence are difficult to associate directly with the best survival skills. At the same time, products of intelligence may increase the chances of survival and adaptation. One possibility, proposed in (Dennett 1995), is that art, and all skills and products of intelligence not directly related to survival, are actually "evolutionary reinforcements", or side effects of skills that develop for other purposes.

Traditional theories of human intelligence have developed primarily through psychometric, cognitive and cognitive-contextual approaches. Psychometric theories investigate the measurement and organization of mental abilities, ranging from general-factor models (Spearman 1904, 1927) to multifactorial and hierarchical models (Thurstone 1938; Vernon 1950; Cattell 1963; Guilford 1967; Carroll 1993). Cognitive approaches investigate the representations and processes underlying intelligent behavior (Hunt et al. 1973; Newell and Simon 1972; Sternberg 1977), whereas cognitive-contextual theories emphasize the diversity of intellectual abilities and their relationship with experience and environmental conditions (Gardner 1983; Sternberg 1985). Other perspectives recognize the significance of non-intellectual abilities, emotional regulation and effective interactions with the environment (Wechsler 1958; Matthews et al. 2007). Although these approaches have contributed substantially to the characterization of human intelligence, their applicability to systems exhibiting fundamentally different forms of cognitive, biological or physical organization remains limited. The development of a more general characterization of intelligence therefore requires the investigation of principles that do not presuppose specifically human cognitive abilities.

A different challenge to conventional conceptions of cognition is provided by the extended mind hypothesis of (Clark and Chalmers 1998). According to this view, cognitive processes need not be confined to the brain, or even to the biological boundaries of an individual. When external objects or environmental structures are reliably integrated into processes such as memory, reasoning, or problem solving, they may function as constitutive components of the cognitive system itself rather than merely as external aids. Cognition can therefore emerge from a coupled system involving the individual and its environment.

The idea behind the *biological approach* is to understand intelligence by identifying its underlying biological basis. Here we find the study of intellectual performance and how it is associated with particular brain regions. This framework includes the many research studies conducted with electroencephalograms, PET and functional magnetic resonance, which aim to identify the brain activations associated with particular stimuli, tasks to be performed and the functional brain connections between the different areas of the brain. The authors of (Lewicki et al. 1992) suggest that, when we consider intelligence to be the ability to process complex information, unconscious processing appears to be much more efficient than conscious processing in processing such information, faster and more "intelligent" in its ability to identify patterns and meanings of stimuli.

The association between intelligence and nervous systems is challenged by studies of cognition in biological systems lacking brains. (Baluška and Levin 2016) review evidence for memory, learning, information processing, decision-making, and adaptive behavior in systems ranging from single cells and plants to non-neural tissues within animal bodies. From this perspective, many mechanisms underlying cognition precede the evolutionary appearance of nervous systems and can be implemented by different forms of biological organization. The authors therefore adopt a functional and minimalist conception of cognition, distinguishing these basic cognitive capacities from higher-order phenomena such as human consciousness or symbolic reasoning. Cognition can consequently be investigated as a property expressed at multiple levels of biological organization rather than as an exclusive product of neural networks. A further extension is provided by (McMillen and Levin 2024), who interpret collective intelligence as a general principle operating across multiple scales of biological organization. Intelligence, from this perspective, may emerge from the coordinated competencies of multiple interacting components. The same general principles can therefore be applied to cellular collectives, multicellular organisms, and animal swarms, suggesting that biological intelligence is intrinsically multiscale and that the distinction between individual and collective intelligence may depend on the level of organization being considered.

An interesting perspective is provided by the study of non-human intelligence. The presence of animal intelligence has been established since the work of the anthropologist J. Goodall, who discovered that chimpanzees can make tools (Goodall 1963). The role of human intelligence in the domination of other species seems obvious. However, in the broader perspective of evolutionary success, intelligence is very little correlated with it. In its simplest form, intelligence can be thought of as the genetic flexibility that allows an organism to regulate its behavior with respect to a relatively rapidly changing environment. From a biological perspective, intelligence can be seen as producing a complex solution to problems that other species often solve in simpler ways: see (Sternberg and Kaufman 2011)'s "Animal Intelligence" field.

To adequately capture the ubiquitous and flexible nature of intelligence, modern frameworks are increasingly moving away from anthropocentric and neurocentric models. The Technological Approach to Mind Everywhere (TAME) framework (Levin 2022) proposes a continuous, non-binary approach to cognition and agency. TAME argues that intelligence - defined as the competency of an entity to navigate specific problem spaces (such as physiological or morphogenetic spaces) to achieve systemic goals - exists across a highly diverse range of substrates, from single cells and biological tissues to synthetic and artificial constructs.

The proposition that life and cognition are intrinsically connected has important precedents in the theory of autopoiesis and the enactive approach to cognition. (Maturana and Varela 1980) characterize living systems as self-producing organizations whose interactions with their environment are inseparable from the maintenance of their organization. Within this perspective, cognition is not restricted to the activity of nervous systems but is understood in relation to the fundamental organization of living systems. (Di Paolo 2005) extends the autopoietic perspective through the concept of adaptivity, emphasizing the ability of organisms to regulate their interactions with the environment in relation to their conditions of viability. This provides a biological foundation for agency, sense-making, and adaptive behavior. The proposed framework similarly regards adaptive interactions as context-dependent. However, it interprets these interactions primarily through their contribution to the persistence and reproductive potential of a species rather than through the viability of an individual autonomous system. The strong life-mind continuity thesis is further investigated by (Kirchhoff and Froese 2017), who examine the relationship between living organization and cognitive processes in the context of enactive theory and the free energy principle. Their account treats the relationship between biological and cognitive phenomena as more fundamental than a contingent association. (Lyon 2006) introduces a biogenic approach to cognition, according to which the investigation of cognitive phenomena should begin with the biological conditions and functional requirements of living systems rather than with the distinctive mental abilities of humans. This approach recognizes survival, reproduction, and environmental interactions as fundamental to understanding the origins and functions of cognition. (Lyon et al. 2021) further develop this perspective through the study of basal cognition, identifying capacities such as sensing, memory, learning, communication, and decision-making across diverse biological systems. More recently, (Dodig-Crnkovic 2026) proposes a unified framework for cognition, intelligence, awareness, and related properties based on embodied information processing across biological systems. Her approach emphasizes the continuity of cognitive phenomena across different biological organizations and their relationship with viability, adaptation, and self-maintenance.

The relationship between intelligence and reproductive success has been investigated directly by (Brennan and Lo 2012). Their evolutionary model characterizes intelligent behavior in terms of its positive association with reproductive outcomes and examines how different degrees of intelligence may emerge through natural selection under environmental and physiological constraints. Watson and Szathmáry (2016) examine the relationship between evolutionary adaptation and learning, arguing that principles originating in learning theory can illuminate the ability of evolutionary processes to accumulate and exploit information derived from previous environmental conditions. A different substrate-independent characterization is proposed by (Legg and Hutter 2007b), who associate intelligence with an agent's ability to achieve goals across a broad range of environments, demonstrating that intelligence can be defined without reference to a particular cognitive architecture or biological substrate.

The development of substrate-independent conceptions of life is closely related to the methodological problems encountered in astrobiology. Definitions derived exclusively from terrestrial biochemical organization may limit the recognition of unfamiliar living systems. The approaches of (Cleland and Chyba 2002; Bartlett and Wong 2020; Marshall et al. 2021) illustrate different strategies for addressing this problem. (Frank et al. 2022) extend the notion of intelligence to the planetary scale, investigating how collective knowledge and technological activity may become integrated into the functioning of coupled planetary systems. Their approach demonstrates the theoretical relevance of considering intelligence beyond the boundaries of individual organisms and species.

The scientific literature analysed demonstrates the scientific relevance of investigating intelligence independently of specifically human cognitive abilities, nervous systems, individual biological boundaries and particular material substrates. They also establish important relationships between intelligence, adaptation, viability and reproductive success. A fundamental question nevertheless remains concerning the possibility of identifying a common functional principle through which these diverse manifestations of intelligence can be interpreted. The considerations developed in Sections 1.1 and 1.2 motivate the investigation of reproductive potential and the mechanisms through which it is realized, maintained or enhanced as complementary foundations for a unified characterization of life and intelligence.

# 2. A UNIFIED THEORY OF VITALITY AND INTELLIGENCE ACROSS CONTEXTS AND SCALES

As outlined in the previous sections, neither life nor intelligence has a universally accepted definition. Existing approaches often characterize these phenomena through sets of properties or functions. The framework proposed here follows a different direction: it treats life and intelligence as continuous properties that can be expressed to different degrees. This approach avoids a strictly binary classification. Entities may exhibit different degrees of vitality depending on their capacity for reproduction, adaptation and persistence, allowing borderline cases to be described without forcing them into an absolute living/non-living distinction. Moreover, the definition is substrate-independent: it does not require cells, metabolism, nucleic acids, nervous systems or any other specifically biological structure. It can therefore be applied to biological, artificial and other systems within the same conceptual framework. An explicit role is assigned to context. Reproduction, adaptation and persistence cannot be evaluated independently of the environmental and temporal conditions in which an entity or species exists. The same system may therefore exhibit different degrees of vitality in different contexts. This contextual dependence also makes it possible to consider reproductive processes occurring over very different spatial and temporal scales without assuming that terrestrial biological reproduction provides the only relevant model. The concept of degree of vitality provides a common language for comparing systems that are normally treated as belonging to entirely different categories. The relevant question becomes not simply whether an entity is alive, but to what extent the species to which it belongs is capable of reproducing, adapting to its context and extending its presence within it. Although a numerical measure of vitality is not developed in the present work, qualitative and, under specified conditions, ordinal comparisons of reproductive potential can be investigated.

The same conceptual structure can be extended to intelligence. Instead of identifying intelligence with particular cognitive faculties, neurological correlates or human-like behaviors, intelligence is interpreted here in terms of the strategies and mechanisms through which a species increases its capacity to persist, adapt and reproduce. This makes intelligence, like life, a contextual and gradual property rather than a binary one. It also shifts the analysis from the intelligence of isolated individuals to the interaction between entities, species and their environment, allowing individual and collective forms of intelligence to be described within the same framework.

The central proposal of this work is therefore that life and intelligence are not independent phenomena. Both can be understood through the reproductive and adaptive potential of a species within a given context. The following sections develop this idea by introducing the concepts of entity, context, species and degree of vitality, and by showing how the same framework can be used to characterize intelligence.

## 2.1 Reproductive potential and the degree of vitality

The central premise of the definition of life proposed in this work is that a living entity is characterized by its belonging to a species capable of reproducing entities that either belong or have the potential to belong to the same species. The fundamental property through which life is characterized is therefore not necessarily a property of the individual entity considered in isolation, but a property of the species to which it belongs. Life is not regarded as a binary attribute that an entity either possesses or does not possess, but as a phenomenon that can manifest itself to different degrees. The quantity through which these different manifestations are conceptually characterized will be referred to as the degree of vitality. This definition requires the introduction of three fundamental concepts: entity, species and context. These concepts constitute the reference framework within which reproductive phenomena can be identified, investigated and compared. None of them requires the prior attribution of life to the systems under consideration. It should therefore be possible to establish such a reference framework independently of whether the corresponding entities would ordinarily be regarded as living or non-living.

The first concept needed is that of **entity**. An entity is defined here as a set of elements, such as particles in the physical sense or elements of an abstract nature, considered as a whole in such a way that it can be identified and distinguished from other entities. The identification of an entity generally involves the recognition of certain properties, structures, functions or relationships among its constituent elements. An entity does not necessarily coincide with a physically continuous or spatially bounded object. An important characteristic required in the identification of an entity is robustness. The identity of an entity should not necessarily be compromised by minor variations in its constituent elements or by changes occurring during its existence. A human being, for example, undergoes continuous transformations in its material composition without ordinarily being considered a different entity. Similarly, a computational entity may preserve its identity despite being transferred between physical devices or undergoing modifications that do not alter its defining characteristics. The identification of an entity also depends on the level of organization under consideration. The fact that a system is composed of entities does not prevent the system itself from being considered an entity. The concept of entity defined here is therefore considerably more general than that of biological organism. In particular, the identification of an entity does not necessarily require the presence of metabolism, genetic information, cellular organization, consciousness or any other characteristic traditionally associated with living systems.

Entities are considered within a **context**, defined as the set of environmental and temporal conditions within which their existence, interactions, transformations and reproduction are investigated. The context constitutes the reference environment in which the phenomena associated with vitality acquire significance. It includes the conditions under which entities exist, the resources available to them, the presence and activities of other entities, and the processes through which these conditions may change over time. In the case of abstract or computational entities, the context may also include the architectures and mechanisms determining their possible interactions and transformations.

The introduction of the concept of context is fundamental because the reproductive capacity of a species cannot generally be characterized independently of the conditions under which reproduction takes place. An entity possessing all the structures ordinarily required for biological reproduction may be unable to reproduce in an environment that does not provide the necessary resources or physical conditions. In many cases, a substantial part of the mechanisms responsible for reproduction may be situated outside the entities themselves.

Particular importance must be attributed to the temporal dimension of the context. An observation conducted over a few seconds may be sufficient to identify certain reproductive processes, while others may require years, centuries or substantially longer periods to become recognizable. The choice of an inappropriate temporal scale may therefore prevent the recognition of reproductive phenomena.

The spatial dimension of the context is equally relevant. A species may possess a high reproductive potential within a limited geographical region while being unable to reproduce under conditions encountered elsewhere.

The context must consequently be specified with sufficient precision to allow the reproductive phenomena under investigation to be meaningfully distinguished from other (or random) processes.

The third fundamental concept is that of **species**. A species is defined here as a set of entities exhibiting one or more common characteristics through which their belonging to the same set can be established and their reproductive dynamics can be investigated. The term species is deliberately used in a much more general sense than in biology. A species, according to the present definition, need not consist of biological organisms, genetically related individuals or entities belonging to a continuous evolutionary lineage. It may consist of physical, artificial or abstract entities that share identifiable structural, functional, organizational or other properties. What is required is that the properties used to identify the species remain sufficiently recognizable despite the differences in the entities.

The concepts of entity and species can be logically introduced in different orders. In some cases, a number of entities are initially identified and their common characteristics subsequently allow the definition of a species. In other cases, the characteristics defining a species may be established before the individual entities belonging to it have been identified. The same entity may also belong to several species, depending on the characteristics through which the corresponding species are defined. For example, a human being may be considered an entity belonging to the human species, to a more general species comprising mammals, or to a species defined through some particular functional or organizational characteristic.

The possibility of defining species with different degrees of generality is particularly important for investigating evolutionary phenomena. If the characteristics defining a species are sufficiently general, transformations occurring among its entities over successive generations may be interpreted as variations within the same species. If more restrictive characteristics are adopted, the same transformations may instead be interpreted as giving rise to entities belonging to different species.

Having introduced the concepts of entity, context and species, it is necessary to clarify what is meant by **reproduction**. In its conventional biological interpretation, reproduction refers to processes through which one or more organisms generate new organisms, generally involving the transmission of hereditary information. In a more general sense, reproduction is understood here as the process through which further entities belonging to a given species are generated within a context. The existence, structure, organization or activity of previously existing entities of the species may contribute, directly or indirectly, to this process, but such a contribution is not assumed to be a necessary condition for reproduction. Reproduction may therefore involve considerable transformations, including changes in material composition, structure, function and the mechanisms responsible for subsequent reproduction. The contribution to the generation of new entities may be direct, as occurs in many conventional biological reproductive processes, or indirect, occurring through modifications of the context, interactions with other species or the maintenance, without implying intentionality or awareness, of external mechanisms responsible for the generation of new entities. A direct parent–offspring relationship is therefore regarded as one possible realization of a reproductive process, rather than as its necessary and universal form. An important consequence of this definition is that the autonomy of reproduction is not regarded as a requirement for vitality. No known biological organism reproduces independently of its context: even organisms capable of reproducing without the direct participation of other organisms require suitable environmental conditions, sources of energy and material resources.

It should also be emphasized that reproduction does not require consciousness, intentionality or the existence of an explicit reproductive objective. The expression "reproductive strategy", when used in this work, is understood in a functional sense. It refers to the organization of the processes through which the reproductive potential of a species is realized, maintained or enhanced, without implying that such processes have been consciously designed or intentionally directed toward reproduction.

Based on the concepts introduced above, the fundamental definition of the present framework can now be formulated. The **degree of vitality of a species is defined as the potential to reproduce the species' entities within a given context.** The formulation deliberately leaves open whether the reproduction of the entities of a species depends on the entities themselves. The mechanisms responsible for their reproduction may be intrinsic to the entities, distributed among them, partially or entirely external to them, involving other species or processes occurring within the context. Life - or, better said, the amount of vitality - can consequently be understood as the manifestation of such reproductive potential.

Also, the use of the term potential is particularly important. The degree of vitality should not be identified exclusively with the number of entities that a species has reproduced, nor with its reproductive rate during a particular period of observation. Several characteristics can contribute to the reproductive potential of a species. These include the rate at which new entities can be generated, the capacity of entities to persist over time, the reliability of the mechanisms responsible for reproduction, the availability of the necessary resources, the capacity to withstand environmental perturbations, and the possibility of extending reproductive activity to new environments. These characteristics are not introduced as independent defining requirements of life. Their significance derives from the contribution they make to the reproductive potential of the species. Metabolism, for example, represents a fundamental mechanism through which biological organisms acquire and transform the resources necessary for their maintenance and reproduction. However, the particular biochemical mechanisms through which this function is realized need not constitute necessary properties of every conceivable species possessing reproductive potential. Similar considerations apply to growth, homeostasis, responsiveness, structural complexity and the storage and transmission of information.

The degree of vitality can also be interpreted in relation to the capacity of a species to maintain and extend its presence within its environment. In this sense, reproductive potential is related to adaptability. A species capable of modifying the mechanisms through which it interacts with its environment may increase the range of conditions within which its reproduction remains possible. The reproductive strategies of a species may also involve modifications of its context that subsequently influence the reproductive potential of the species itself: reproductive potential may also depend on the capacity to transform the environment to which it must adapt.

The concept of degree of vitality also provides a possible perspective through which evolutionary phenomena and the emergence of increasingly complex forms of organization can be investigated. The characteristics ordinarily associated with living organisms may be interpreted as the results of processes through which species have developed mechanisms contributing to their reproduction. An increase in organizational complexity may constitute one possible means of increasing vitality. Nevertheless, complexity should not be identified directly with vitality. A more complex entity does not necessarily belong to a species possessing greater reproductive potential than a species composed of simpler entities.

A fundamental principle of the proposed definition of degree of vitality is its dependence on the reference framework adopted. The degree of vitality is characterized with reference to the entities identified, the species defined through their common characteristics, and the context within which their reproductive phenomena are considered. Vitality is therefore not assumed to possess an absolute, context-independent value. The same species may exhibit different degrees of vitality in different contexts. The reproductive potential of the human species can be investigated over periods corresponding to individual lifespans, successive generations or geological eras. The explicit introduction of this contextual relativity is important when considering possible manifestations of life substantially different from those encountered on Earth. The spatial and temporal scales characteristic of terrestrial organisms should not necessarily be assumed to provide the appropriate scales for investigating every possible reproductive phenomenon.

The proposed definition of life shifts the fundamental reference of vitality from the individual entity to the species. The inability of an individual entity to reproduce does not necessarily prevent it from being considered a living entity. An individual organism may be sterile, may not yet have acquired the capacity to reproduce, may have lost such a capacity, or may belong to a collective organization in which reproductive functions are performed exclusively by a subset of its entities. Nevertheless, it may belong to a species possessing considerable reproductive potential. This interpretation also requires a reconsideration of the concept of **death**. Death is ordinarily defined as the irreversible cessation of the vital functions of an organism. However, even within conventional biological definitions, the identification of the exact moment at which death occurs may be difficult, since the functions and processes associated with life do not necessarily cease simultaneously throughout an organism. Within the framework proposed here, death is defined as the irreversible loss, within a given context, of the characteristics through which an entity can be recognized as belonging to a given species. Death therefore concerns the relationship between an entity and a species, rather than the disappearance of vitality itself. Although vitality is regarded as a gradual property, the belonging of an entity to a given species may be characterized in categorical terms, provided that sufficiently precise criteria for membership have been established. Death may therefore constitute a transition between two conditions of an entity without requiring a corresponding discontinuity in the degree of vitality. Death does not necessarily coincide with the loss of the individual capacity to reproduce. An important consequence of this definition is that death does not necessarily imply the disappearance of the entity in every possible sense.

Although the degree of vitality is defined as the reproductive potential of a species within a context, the present work does not introduce a general procedure through which this potential can be numerically determined. The term degree is used to express the hypothesis that vitality admits gradual characterization, rather than to imply that a universal numerical measure has already been established. The characterization of reproductive potential may require the investigation of several complementary dimensions. Whether these dimensions can ultimately be integrated into a single numerical quantity, and under which assumptions such an integration would be meaningful, remains an open question. The absence of a general quantitative formulation does not prevent the degree of vitality from providing a conceptual basis for investigating and comparing reproductive phenomena.

## 2.2 Intelligence as the realization of reproductive potential

The central premise of the definition of intelligence proposed in this work is that intelligence and life constitute two aspects of the same fundamental phenomenon. While life is characterized through the potential to reproduce the entities of a species within a given context, intelligence concerns the mechanisms and strategies through which this potential is realized, maintained or enhanced.

Intelligence is ordinarily regarded as a phenomenon whose most remarkable manifestations are associated with the human species. The ability to reason, communicate through complex languages, acquire and transmit knowledge, develop technologies and deliberately modify the environment has traditionally occupied a central position in the characterization of intelligence. The perspective adopted in the present work follows a different direction. Rather than starting from the characteristics of human intelligence and investigating whether and to what extent similar characteristics are present in other entities, it seeks to identify a more general principle through which the various manifestations of intelligence can be interpreted. **Intelligence is defined as the set of mechanisms and strategies through which the potential to reproduce the entities of a species within a given context is realized, maintained or enhanced.**

Similarly to the definition of degree of vitality, this formulation deliberately leaves open whether the mechanisms and strategies through which intelligence manifests itself depend on the entities of the species considered. Such mechanisms may be intrinsic to the entities, distributed among them, or partially or entirely external to them, involving other species or processes occurring within the context. The definition of intelligence is consequently based on the same three fundamental concepts introduced for the definition of life: entity, species and context.

The first aspect to be considered concerns the entity. Within the proposed framework, the significance of the characteristics and abilities of individual entities is investigated through their relationship with the reproductive potential of the species to which they belong. An entity may possess structures, functions or behavioral characteristics through which it interacts with other entities and with its context. These characteristics may allow it to acquire resources, respond to environmental changes, preserve its organization, communicate information or modify the conditions under which it exists. To the extent that these mechanisms contribute to the realization, maintenance or enhancement of the reproductive potential of the species considered, they constitute manifestations of intelligence. The possible contribution of an individual entity to the intelligence associated with a species should therefore not be investigated exclusively through the complexity or effectiveness of its behavior considered in isolation.

The second aspect concerns the **context**. As in the case of vitality, intelligence cannot generally be characterized independently of the conditions within which its mechanisms operate. The relativity of intelligence with respect to the context implies that the same behavior cannot necessarily be regarded as a manifestation of the same degree of intelligence under different circumstances. In the case of the temporal dimension of the context, the consequences of a particular activity for reproductive potential may become recognizable only after periods considerably longer than those over which the activity itself takes place. An important aspect of intelligence concerns not only the capacity of entities to respond to the conditions imposed by their context, but also the possibility of modifying these conditions. Adaptation is frequently interpreted as a process through which the characteristics or behaviors of entities change in response to their environment. However, the reproductive potential of a species may also be enhanced through mechanisms that transform the environment itself, making it more favorable to the existence and reproduction of its entities.

The third aspect concerns the **species**. Since the degree of vitality is fundamentally a property of a species within a context, intelligence must also be investigated with reference to the species whose reproductive potential is realized, maintained or enhanced. The intelligence associated with a species may depend substantially on the organization of interactions among its entities, the distribution of functions among them, the mechanisms through which information is maintained and transmitted, and the relationships established with other species and with the context. An important consequence of the proposed definition is that the species with respect to which intelligence is characterized does not necessarily coincide with the species whose entities implement the corresponding mechanisms. The activities of entities belonging to one species may contribute substantially to the reproductive potential of another species. Intelligence may therefore manifest itself through relationships among different species and may be investigated from the perspective of each of the species involved. For example, the mechanisms through which automobiles are produced depend substantially on human knowledge, industrial organization and technological infrastructures. If automobiles are regarded as entities belonging to a species in the generalized sense introduced in the previous section, the intelligence associated with their reproductive potential need not be situated within the automobiles themselves. Such an interpretation does not imply that individual automobiles possess cognitive abilities analogous to those of human beings.

As discussed in the previous section concerning reproduction, intelligence does not require consciousness, intentionality or will: the absence of a nervous system, sensory organs, learning mechanisms or the capacity to represent information does not, in itself, prevent the mechanisms through which reproductive potential is realized from being regarded as manifestations of intelligence within the meaning proposed here.

The concept of intelligence also provides a possible perspective through which adaptation and evolutionary phenomena can be investigated. The development of mechanisms allowing the entities of a species to respond to changes in their context, modify their environment or establish new forms of interaction may contribute substantially to the maintenance and enhancement of reproductive potential.

More generally, intelligence should not be identified exclusively with the capacity of a species to prevail over other species. Competitive mechanisms may contribute substantially to reproductive potential, but similar consequences may be obtained through cooperation, specialization and the establishment of relationships of mutual dependence.

A fundamental proposition of the present work is that vitality and intelligence constitute complementary aspects of the same underlying reproductive organization. The degree of vitality characterizes the potential to reproduce the entities of a species within a context, whereas intelligence characterizes the mechanisms and strategies through which this potential is realized, maintained or enhanced. Their relationship is therefore constitutive within the proposed framework.

Life is the potential for more life. Intelligence is its realization.

# 3. EXAMPLES

The following examples investigate the applicability and explanatory scope of the proposed framework. Biological systems constitute the primary reference for examining the relationships among reproductive potential, reproductive organization, adaptation and intelligence. Artificial, computational and other physical systems are subsequently considered to show the extent to which the framework remains applicable independently of conventional biological substrates.

These examples are not intended to establish that all reproductive systems possess equivalent organizational or evolutionary characteristics. Rather, they provide a basis for investigating their similarities, differences and dependencies through a common set of conceptual principles.

Qualitative and ordinal comparisons can be developed by considering specific characteristics of reproductive organization. Although the degree of vitality is characterized with reference to a particular context, this does not preclude comparisons between species investigated within different contexts, provided that the assumptions underlying such comparisons are made explicit. Certain characteristics, such as the existence of asymmetric reproductive dependencies, the availability of alternative reproductive mechanisms and the constraints affecting the generation of new entities, may remain significant across different spatial and temporal scales. The comparisons proposed in this section should consequently be understood as considerations concerning reproductive potential, rather than as the establishment of a definitive and universal hierarchy of vitality.

## 3.1 Biological systems

As a first example, we consider the species of **human beings**. The entities are individual human organisms, while the species is defined through the biological and organizational characteristics through which such organisms can be identified. The context is the terrestrial environment, and the temporal scale considered corresponds to human lifespans. Within this context, the species exhibits considerable reproductive potential. The mechanisms responsible for the reproduction of its entities include not only those directly associated with biological reproduction, but also a wide range of mechanisms contributing to the establishment and maintenance of the conditions under which reproduction is possible. Many of the activities ordinarily regarded as manifestations of human intelligence can be interpreted in relation to these mechanisms. The human species will serve as an initial reference for the subsequent examples.

A particularly interesting comparison with human beings is provided by **bacteria**. The entities considered are individual bacterial cells. Depending on the characteristics adopted, the species may be defined as a particular biological species of bacteria or as a broader set of bacterial organisms sharing certain structural and functional properties. The context is the terrestrial environment. The temporal scale may range from relatively short periods, during which numerous reproductive events can occur, to geological periods over which bacterial populations have persisted and evolved. Bacteria exhibit reproductive mechanisms that differ considerably from those of human beings. Their relatively simple organization, the rapidity with which many of them can reproduce under favorable conditions, and the capacity of different bacterial groups to exist within a wide range of environments represent particularly significant aspects of their reproductive potential. The mechanisms through which bacteria acquire resources, respond to environmental conditions, exchange genetic material and maintain the possibility of reproduction constitute manifestations of intelligence according to the definition proposed in this work. Human beings possess mechanisms allowing them to transform their environment on a considerable scale, while bacteria possess mechanisms allowing them to reproduce rapidly, persist over extended periods and occupy environments inaccessible to human beings without substantial technological support. Human beings, despite their considerable capacity to modify their context, remain dependent on a comparatively restricted range of conditions for their existence and reproduction. Moreover, humans depend extensively on microbial processes, whereas numerous bacterial populations can maintain reproduction independently of human beings. Compared with the human species, the species comprising bacterial organisms exhibits a broader diversity of reproductive mechanisms, a wider range of environments compatible with reproduction and a substantially longer history of evolutionary persistence. These characteristics provide grounds for attributing greater reproductive potential to bacteria along several relevant dimensions, even if the comparison involves groups defined at different levels of generality.

**Biological viruses** provide an example of entities whose reproductive mechanisms depend substantially on other entities. The species considered may consist of viruses sharing certain structural, genetic or functional characteristics, while the entities may be identified, for example, as individual viral particles. As in the preceding examples of bacteria and human beings, the context considered is the terrestrial one. The mechanisms responsible for viral reproduction are distributed across the viral entities themselves and the biological context in which they exist. A comparison between a viral species and a host species whose entities provide the cellular machinery necessary for viral reproduction reveals an asymmetric reproductive dependence. If the reproduction of a particular viral species necessarily depends on the presence of a particular host species, while the reproduction of the host species does not depend on the presence of that virus, the reproductive potential of the viral species is subject to an additional constraint. This constraint restricts the capacity of the viral species to establish and maintain reproduction throughout the context, regardless of the number of viral entities that can be generated within individual hosts. All other relevant conditions being comparable, this asymmetric reproductive dependence provides a basis for attributing a lower degree of vitality to the viral species. This example represents a deliberately simplified situation intended to illustrate the significance of reproductive dependence. A more comprehensive comparison would require consideration of additional phenomena, including genetic mutations, changes in host range, viral evolution and the coevolutionary dynamics between viruses and their hosts.

Another interesting example is provided by **social insects**, such as ants, bees and termites. In this case, the reproductive phenomena can be investigated through different definitions of entities and species. Individual insects may be considered entities belonging to a biological species. Alternatively, entire colonies may be regarded as entities belonging to a more general species characterized by the collective organization of their constituent organisms. The context includes the terrestrial environments within which such colonies exist, while the temporal scale may correspond either to the lifespans of individual insects or to the longer periods over which colonies persist and generate new colonies. When individual insects are considered as entities, the reproductive organization of the species is characterized by a considerable differentiation of functions. Many individuals do not reproduce directly but participate in activities supporting the acquisition of resources, the protection of the colony, the maintenance of its organization and the development of new individuals. When colonies are considered as entities, the generation of further colonies constitutes a reproductive phenomenon occurring at a different organizational level. The reproduction of a colony may involve the dispersal of reproductive individuals, the division of an existing colony or other mechanisms, depending on the species considered. The reproductive activities observed at these two levels are related but do not necessarily coincide. The generation of additional insects does not necessarily imply the generation of additional colonies. This example illustrates how different definitions of entities and species can provide complementary interpretations of the same biological phenomena. Intelligence can manifest itself at several organizational levels, without necessarily being attributable to any individual entity considered in isolation. When comparing the degree of vitality of social insect colonies with that of the species previously considered, particular importance should be attributed to the effectiveness and persistence of their reproductive organization. Ants, for example, have maintained and diversified their reproductive mechanisms over more than one hundred million years, extending their presence across a considerable variety of terrestrial environments. Human beings possess substantially more sophisticated mechanisms for deliberately transforming their environment, but the effectiveness of these mechanisms over comparable evolutionary timescales has yet to be demonstrated. The collective organization, environmental adaptability and evolutionary persistence of social insect colonies identify several dimensions along which their reproductive potential may be compared with that of human populations. Bacterial populations exhibit different characteristics, including rapid reproduction under favorable conditions, considerable metabolic diversity and persistence across extensive evolutionary timescales. These comparisons illustrate how different forms of reproductive organization may exhibit distinct strengths and constraints. An overall ordering of vitality among these groups would require additional assumptions concerning the relative significance of these characteristics.

Let us now consider the species composed of **human corpses**. The entities are the identifiable physical remains of human organisms whose organization has undergone the irreversible transformations associated with death. The context is the terrestrial environment, with a temporal scale extending from individual human lifespans to several centuries. This example acquires particular significance in relation to the definition of death introduced in the previous section. When a human being dies, the resulting entity usually acquires the characteristics of human corpses. The death of an entity with respect to a species may therefore coincide with the emergence of an entity belonging to another species. New human corpses are generated through the death of human beings: the term reproduction is applied here exclusively in its generalized sense. The generation of new corpses does not ordinarily involve a causal contribution from previously existing corpses. Therefore, the reproductive potential of the species is necessarily dependent on the existence of human beings. Furthermore, the generation of new corpses is constrained by the occurrence of human deaths, each of which can ordinarily give rise to no more than one identifiable human corpse. The entities of the species also generally undergo transformations through which their defining characteristics progressively disappear. The reproductive potential of the species of human corpses is therefore characterized by a particular combination of dependencies, limitations concerning the generation of new entities, and mechanisms affecting their persistence. These considerations support the attribution of a comparatively lower degree of vitality to this species than to the human species from which its entities originate.

## 3.2 Non-biological systems

**Items produced in series, with automobiles serving as an example.** We now consider the species of objects produced in series. These include objects exhibiting different degrees of structural and functional complexity, as well as different levels of automation in their behavior. To illustrate this example, we consider automobiles. The entities are individual automobiles, while the species consists of all automobiles sharing the structural and functional characteristics through which they can be identified as such. The context is the terrestrial environment, including the industrial, technological and social conditions under which automobiles are produced and employed. For convenience, we consider a temporal scale of several decades. Alternatively, the species could be defined as the set of automobiles belonging to a particular model, possessing certain technological characteristics or existing within a particular geographical region. Each of these choices would lead to different considerations concerning the corresponding degree of vitality. The reproductive potential of the species of automobiles derives from the fact that, as long as the corresponding production mechanisms remain operative, new automobiles are generated as clearly identifiable entities belonging to the species considered. One could object that the reproduction of automobiles depends entirely on human activities and that automobiles do not possess autonomous reproductive mechanisms. However, the proposed definition of vitality does not require that the mechanisms responsible for reproduction be situated within the entities themselves. The dependence of automobiles on human beings nevertheless constitutes a significant element in comparing the degrees of vitality of these two species. Under the conditions considered here, it is reasonable to attribute a lower degree of vitality to the species of automobiles than to the human species. The species also undergoes transformations over time, as new automobile models acquire different structural, technological and functional characteristics. Provided that these entities continue to exhibit the characteristics defining the species, such transformations may be interpreted as variations occurring within the same species. Regarding the robustness of entity identification, an automobile may undergo considerable modifications, including the replacement or removal of certain components, without necessarily ceasing to be identifiable as the same entity. The example of automobiles illustrates how the production of artificial entities can be interpreted as a reproductive phenomenon without requiring the presence of biological structures, autonomous reproductive mechanisms or consciousness.

**The celestial bodies of a galaxy.** The entities are individual celestial bodies, such as stars, planets, moons and other physical structures of sufficient size to be spatially distinct and robustly identifiable, while the species consists of all such entities belonging to a particular galaxy. The context is defined through the physical and chemical conditions of galaxies, with a temporal scale extending over millions or billions of years. Although a galaxy is not a completely isolated physical system, it can, for the purposes of this example, be regarded as a relatively bounded environment with a limited availability of matter. New celestial bodies are generated through physical processes involving the accumulation, redistribution and transformation of matter. Existing celestial bodies may also contribute to the generation of further entities through gravitational interactions, fragmentation and the release of matter and energy into their surroundings. The reproductive potential of this species is substantially constrained by the finite quantity of matter available within the context. Indeed, the generation of new celestial bodies necessarily involves the redistribution of matter already present within the galaxy, either in the form of existing celestial bodies or as more diffuse material. Although the conservation of matter and energy also imposes constraints on biological and artificial reproduction, the mechanisms through which celestial bodies can modify the conditions necessary for their reproduction, exploit available resources and extend their presence beyond the context considered are comparatively restricted. Biological species and mass-produced objects, by contrast, benefit from more flexible mechanisms through which resources can be acquired, transformed and employed in the generation of further entities. On the basis of these considerations, we attribute to the species of celestial bodies within a galaxy a lower degree of vitality than that of human beings and mass-produced objects. The example illustrates how the reproductive potential of a species depends not only on the resources available within its context, but also on the mechanisms through which these resources can be exploited to generate further entities.

**Cities of Earth.** We define the entities as inhabited centers containing more than a specified number of inhabitants, which for convenience may be established at one hundred. The species consists of all inhabited centers exhibiting the characteristics adopted in this definition. The context is the planet Earth, with a temporal scale extending over centuries or millennia. An inhabited center may be characterized as a spatially identifiable concentration of dwellings, infrastructures and human activities, within which the density of inhabitants is greater than that of the surrounding environment. A particularly interesting aspect of this example concerns the robustness of entity identification. Over extended periods, a city may undergo considerable transformations in its population, buildings, infrastructures, institutions and territorial extension while remaining identifiable as the same entity. The reproduction of the species occurs through the establishment of new inhabited centers. The mechanisms responsible for their generation may include migration, the availability of resources, economic activities, technological development, political organization and the transformations introduced into the surrounding environment. Existing inhabited centers may contribute substantially to the generation of further inhabited centers. The movement of populations, the development of transportation networks, the acquisition and transmission of knowledge and the establishment of economic relationships may create conditions favorable to the formation of new settlements. The species may therefore possess considerable reproductive potential, particularly because its entities can contribute to the transformation of the context in which further entities are generated. The extension of transportation and communication infrastructures, for example, may make the establishment of inhabited centers possible in environments where it was previously difficult. Nevertheless, the species defined here is strictly dependent on the existence of human beings. While human beings may exist without forming inhabited centers of the type considered, such centers cannot exist or be reproduced independently of the presence of human beings. This asymmetric dependence provides an argument for attributing a lower degree of vitality to the species of human settlements than to the human species within the context considered. A comparison with mass-produced objects also reveals important differences. The generation of an inhabited center generally requires the establishment of numerous interconnected conditions, including the presence of inhabitants, infrastructures and mechanisms supporting their persistence. Many mass-produced objects can instead be generated through comparatively standardized and repeatable processes. These differences provide elements for comparing their reproductive potentials, although the corresponding comparison depends on the particular species of objects considered. The example of inhabited centers is also relevant to the definition of death introduced in the previous section. A city may cease to belong to the species considered when its defining characteristics are irreversibly lost. The abandonment of a city, however, does not necessarily constitute its death if the conditions allowing it to recover the characteristics through which its belonging to the species is established remain present.

**Non-manufactured metal pieces.** We now consider the species composed of identifiable pieces of metal whose generation does not occur through standardized industrial production. For convenience, the entities may be defined through certain characteristics of material composition, physical continuity and minimum size. The context is the terrestrial environment, and the temporal scale corresponds approximately to that of a human lifespan. New entities belonging to this species may be generated through the fragmentation, separation, accumulation or transformation of metallic materials. For example, the division of a metallic piece into several smaller pieces may constitute a reproductive process, provided that the resulting entities exhibit the characteristics through which their belonging to the species is established. The reproductive potential of the species may be substantially constrained by the availability of metallic materials, the physical and chemical conditions of the environment and the mechanisms through which further identifiable entities can be generated. Consider, for example, a context within which a finite quantity of metallic material is available and the generation of new entities occurs exclusively through fragmentation. If a minimum size or mass is required for an entity to belong to the species, the number of entities that can be generated through successive fragmentation is necessarily limited. This example illustrates that the generation of an increasing number of entities does not necessarily imply a corresponding increase in reproductive potential. Successive reproductive events may instead progressively reduce the possibility of generating further entities.

**Scientific theories.** Another example is provided by scientific knowledge. We define the entities as individual scientific theories, independently of their particular disciplinary domain, while the species consists of theories sharing the characteristics through which they can be identified as scientific theories. The context is the intellectual, cultural and technological environment within which scientific knowledge is developed, with a temporal scale extending over decades or centuries. Scientific theories are entities of an abstract nature. Their identification does not depend on a particular physical implementation, since the same theory may be represented in different books, languages, minds or computational systems while remaining identifiable as the same abstract entity. The communication of an existing theory to another researcher does not necessarily constitute the generation of a new theory. Rather, it may contribute to the persistence and dissemination of the existing entity. When the theories themselves are considered as entities, reproduction occurs through the generation of further theories. A new theory may originate through the combination, modification, refinement or generalization of concepts belonging to previously existing theories. It may also emerge through processes whose relationship with previous theories is less direct. Scientific knowledge consequently exhibits mechanisms through which existing entities may contribute to the generation of further entities belonging to the species. A particularly fertile theory may stimulate the development of numerous new theories, establish relationships among previously distinct scientific domains or provide the conceptual foundations through which new problems become investigable. Scientific theories also undergo transformations in relation to their context. The acquisition of new empirical evidence, the development of new instruments of investigation and the introduction of different mathematical or conceptual approaches may modify the conditions under which theories are formulated, maintained or replaced. The reproductive potential of scientific theories may be considerable because their generation is not subject to the same material constraints as the generation of many physical entities. Nevertheless, their existence, development and transmission require mechanisms supporting the representation and processing of information. Within the context of human scientific activity, these mechanisms depend substantially on the existence of human beings and their cultural and technological organizations. While human beings existed before the development of modern scientific theories, the reproduction of scientific theories within this context depends on human activities. This relationship provides an element for comparing the vitality of the two species. However, if the context were extended to include artificial systems capable of independently generating and investigating scientific theories, the corresponding reproductive dependencies could undergo substantial transformations. Scientific theories are particularly interesting because their reproductive potential may involve the generation of new entities through processes operating within an abstract domain, while their persistence and reproduction are supported by mechanisms implemented through different physical substrates. The present theory itself provides an example of the phenomenon being investigated. Its formulation, dissemination, criticism, modification and possible contribution to the generation of further theories constitute processes through which its relationship with the reproductive potential of the species of scientific and philosophical theories can be considered.

**Algorithms.** Let us now consider the species of computer algorithms. The entities may be defined as identifiable computational procedures through which particular operations can be performed. The context includes the computational, technological and social environments within which such algorithms are developed, implemented and employed. The temporal scale may range from fractions of a second to decades, depending on the reproductive phenomena considered. As in the example of scientific theories, an important distinction must be made between algorithms as abstract entities and their individual implementations. The same algorithm may be implemented within numerous computational systems without necessarily constituting a plurality of distinct abstract algorithms. Alternatively, the entities may be defined as individual software instances, in which case copying, installation and deployment may constitute mechanisms through which further entities belonging to the species are generated. The generation of new algorithms may involve human activities, computational processes or combinations of the two. Artificial intelligence systems capable of generating and modifying computer code provide an example of mechanisms through which the production of computational entities can be partially automated. The reproductive potential of these species may be particularly considerable within computational environments. The generation, modification and dissemination of software can occur over temporal scales substantially shorter than those ordinarily associated with the reproduction of biological organisms or the production of physical objects. Nevertheless, the reproductive mechanisms depend on the existence of physical infrastructures, energy sources, computational resources and the processes through which these conditions are maintained. Two different contextual scenarios are particularly interesting. In the first, the context is primarily defined as the computational environment, including networks of interconnected devices and infrastructures supporting the generation, storage and execution of software. Within this context, computational entities may exhibit considerable reproductive potential without requiring the capacity to perform direct transformations of their physical surroundings. In the second, the context includes artificial entities capable of interacting directly with the physical environment, such as robotic systems. Computational mechanisms may then participate in the acquisition and transformation of resources, the modification of physical infrastructures and the production of further artificial entities. The integration of computational and physical mechanisms may therefore extend the range of conditions and processes through which the reproductive potential of computational species is realized. It may also modify their dependence on human activities.

## 3.3 Comparative analysis

The examples considered above demonstrate that reproductive potential can be investigated across systems differing considerably in their material composition, structural complexity and organizational characteristics. Previously existing entities may contribute directly or indirectly to the generation of further entities belonging to the same species, but reproductive mechanisms may also be distributed among different species or situated entirely within the context. The generation of human corpses illustrates how reproduction may occur independently of any contribution from previously existing entities of the species. These differences are relevant to the characterization of vitality, but none constitutes a universal criterion for distinguishing living from non-living systems. Several characteristics provide a basis for qualitative and ordinal comparisons of the reproductive potential of different species. These include the constraints affecting reproduction, the availability of alternative reproductive mechanisms, the possibility of modifying the context, the persistence of reproductive potential over extended periods and the capacity to reproduce within different environments. Asymmetric reproductive dependencies are particularly significant: a species whose reproduction necessarily depends on another species is subject to constraints that the latter does not necessarily experience with respect to the former. Such structural relationships allow meaningful comparisons even across different spatial and temporal scales.

The examples also demonstrate the importance of the reference framework adopted. The same processes may acquire different significance depending on the definition of entities, species and context, as illustrated by social insect colonies, scientific theories and computational entities. Similarly, the death of an entity with respect to a species may contribute to the reproduction of entities belonging to another species. Death and reproduction may therefore constitute complementary interpretations of the same transformation.

Although these examples do not establish a universal quantitative measure of vitality, they illustrate the possibility of investigating phenomena ordinarily assigned to substantially different conceptual categories through a common principle: the potential to reproduce the entities of a species within a given context. The diversity of reproductive mechanisms consequently reflects the diversity of the manifestations of both life and intelligence. From this perspective, life and intelligence need not be regarded as exceptional phenomena emerging exclusively from particular forms of biological organization, but as phenomena whose manifestations are considerably more widespread than those ordinarily recognized.

# 4. SCIENTIFIC IMPLICATIONS OF THE PROPOSED THEORY

The objective of the present section is to examine the consequences of the proposed framework. The definitions introduced in this work suggest that the study of life and intelligence should not necessarily begin with the identification of particular properties possessed by individual entities, but rather with the investigation of the processes through which further entities belonging to a species can be generated within a context. This change of perspective has consequences extending beyond the generalization of the concepts themselves.

## 4.1 Recognition of life and intelligence

One of the most immediate consequences of the proposed framework concerns the way in which manifestations of life and intelligence can be recognized. Conventional approaches generally begin by investigating whether an entity possesses characteristics previously identified as representative of living or intelligent systems. According to the present framework, instead, the recognition of life and intelligence requires a different initial operation: the identification of entities, the definition of the species to which they belong and the investigation of the processes through which further entities of the species can be generated within a context. The absence of characteristics ordinarily associated with biological organisms or cognitive systems does not constitute sufficient evidence for excluding the possibility of vitality. Conversely, the presence of highly complex structures or behaviors does not necessarily indicate a considerable degree of vitality.

An important methodological consequence is that the investigation of life and intelligence cannot necessarily be conducted through the observation of individual entities in isolation. An entity may reveal very little about the mechanisms responsible for its reproduction, particularly when such mechanisms are distributed among different entities, implemented through interactions among different species or situated entirely within the context. This perspective suggests that human beings may already be interacting with numerous manifestations of intelligence without recognizing them as such. The scientific relevance of these interactions concerns the possibility of understanding the mechanisms through which different species maintain and enhance their reproductive potential, including mechanisms that operate independently of consciousness, intentionality and forms of information processing comparable to those of human beings.

The investigation of vitality within the proposed framework involves several methodological operations: identifying the entities and their organizational level; specifying the characteristics defining the species; delimiting the relevant spatial, temporal and environmental context; identifying the processes responsible for generating further entities; investigating the contribution of existing entities and external mechanisms; and examining the conditions under which reproductive potential can be maintained, enhanced or lost. The application of these operations provides a common methodological structure for comparative investigations of different reproductive systems.

## 4.2 The origin of life and death

The gradual characterization of vitality introduces important consequences for the investigation of the origin of life. The question of when life first appeared ordinarily presupposes the possibility of identifying a transition between non-living and living systems. According to the present framework, however, such a transition need not correspond to the emergence of vitality itself. It may instead correspond to the emergence of a particular form of reproductive organization that allowed a considerable increase in the reproductive potential of certain species. The emergence of autocatalytic processes, hereditary mechanisms, cellular organization and other characteristics associated with biological organisms would represent particularly significant developments in reproductive organization, without necessarily establishing a boundary separating the presence of vitality from its absence. The generalization of reproduction also makes it possible to distinguish between the generation of the first entity belonging to a species and the subsequent reproduction of the species' entities. The mechanisms responsible for the initial emergence of a species need not coincide with those responsible for its subsequent reproduction.

This distinction has consequences for experimental investigations concerning the origin of life. Rather than exclusively attempting to identify the moment at which a chemical system becomes living, it would be possible to investigate how successive transformations of physical and chemical organization affect the potential for further entities of particular species to be generated. The identification of increases in reproductive potential could provide information concerning the emergence of new forms of organization, independently of whether the corresponding systems satisfy conventional definitions of biological life. Analogous considerations apply to death. According to the definition introduced in the present work, the death of an entity concerns the irreversible loss of the characteristics through which its belonging to a species is established. It does not necessarily imply the disappearance of reproductive potential, either at the level of the species to which the entity belonged or with respect to other species. The death of entities belonging to one species may itself constitute part of the reproductive mechanisms of another species.

## 4.3 Spatial and temporal scales of reproductive phenomena

A particularly important consequence of the proposed framework concerns the spatial and temporal scales within which life and intelligence are investigated. Human beings ordinarily recognize biological and cognitive phenomena through observations conducted over periods compatible with their own perceptual and experimental capacities. However, there is no fundamental reason to assume that these scales are appropriate for the investigation of manifestations of vitality. Consider a species whose entities undergo recognizable transformations over periods of millions of years: an observation conducted over several decades might provide little evidence concerning their reproductive dynamics. In such cases, the apparent absence of manifestations of life or intelligence could derive from the inadequacy of the observational framework rather than from the absence of reproductive potential. Similar considerations apply to spatial scales. The mechanisms responsible for the reproduction of a species may be distributed across regions substantially larger than those occupied by its individual entities. These considerations suggest that the recognition of unfamiliar manifestations of life should involve observations conducted across multiple spatial and temporal scales. The characteristic scales of a reproductive phenomenon should, as far as possible, be inferred from the phenomenon itself rather than predetermined exclusively through reference to known biological systems.

## 4.4 Implications for astrobiology and the recognition of unfamiliar life

The considerations developed above have particularly significant implications for astrobiology and the search for extraterrestrial intelligence. Existing approaches to the investigation of extraterrestrial life are necessarily influenced by the characteristics of life known on Earth. The search for water, organic molecules, atmospheric disequilibria and other possible biological signatures is scientifically justified by our knowledge of terrestrial biological systems. Similarly, the search for technological signatures associated with extraterrestrial intelligence derives from our understanding of the technologies developed by human beings. However, the proposed framework suggests that these approaches could be complemented by investigations that do not presuppose the particular material or organizational characteristics of known manifestations of life and intelligence. Rather than exclusively searching for entities exhibiting properties associated with terrestrial organisms, one could investigate the recurrent generation of identifiable structures within unfamiliar environments. This would require the identification of entities, the recognition of characteristics shared by different entities and the investigation of the environmental conditions and processes associated with their generation.

## 4.5 Experimental investigation of reproductive potential

One of the most important scientific developments arising from the proposed framework concerns the possibility of establishing methodologies through which reproductive potential can be experimentally investigated and eventually characterized quantitatively. As discussed previously, the present work does not introduce a universal numerical measure of vitality. Nevertheless, the identification of characteristics relevant to reproductive potential provides a basis for developing experimental investigations. A fundamental distinction must be made between the observation of reproductive events and the characterization of reproductive potential. The number of entities generated within a particular period provides information concerning realized reproduction, but it does not necessarily characterize the potential for subsequent reproduction. Two species may exhibit comparable reproductive rates under existing environmental conditions while differing considerably in their capacity to maintain reproduction when these conditions undergo transformations.

Experimental investigations could therefore involve controlled modifications of the context, followed by observations of the corresponding reproductive dynamics. Relevant variables could include the availability of resources, the presence or absence of other species, the accessibility of reproductive mechanisms and the physical or organizational conditions affecting their effectiveness. Particular attention could be attributed to the possibility of maintaining or recovering reproductive activity following environmental perturbations. Controlled modifications of the context could allow the investigation of the extent to which perturbations influence the maintenance of reproductive potential. Such experiments could provide a basis for detecting and comparing vitality without necessarily requiring a universal numerical measure.

# 5. THEORETICAL CONTEXT AND CRITICAL DISCUSSION

Several of the fundamental principles underlying the present framework have important precedents in the scientific literature. The following discussion examines the relationship between the present framework and previous contributions, identifying both elements of continuity and substantial differences.

Classical biological definitions, such as those discussed by (Jeuken 1975; Nealson and Conrad 1999; Koshland 2002), characterize life through combinations of properties. These properties provide effective instruments for characterizing known biological organisms: the present work does not question the biological relevance of these properties, but rather their status as constitutive requirements of life. According to the proposed framework, metabolism, homeostasis, growth, responsiveness and structural organization can be interpreted as mechanisms through which particular species maintain or increase their reproductive potential within specific contexts. Their relevance consequently derives from the contribution that they make to the persistence and reproduction of the species, rather than from their inclusion in a predetermined list of defining properties. The biochemical perspective remains fundamental to explaining the mechanisms through which terrestrial life is realized. The present framework operates at a different level of abstraction: it seeks to characterize the function performed by these mechanisms independently of their particular biochemical implementation.

The possibility that life cannot be adequately characterized through a binary distinction has important precedents in the literature. (Bedau 1998) identifies the existence of intermediate forms between living and non-living systems as one of the fundamental problems concerning the nature of life. His analysis also emphasizes the relationships between different levels of biological organization, the distinction between material composition and organizational form, and the connection between life and mind. These questions are closely related to the objectives of the present work. (Malaterre 2010) introduces the concept of lifeness signatures, characterizing systems through combinations of functions associated with living phenomena. (Malaterre and Chartier 2021) further develop this approach by identifying multiple dimensions of lifeness through an empirical analysis of the scientific literature. (Bender et al. 2026; Abbott and Persson 2026) provide additional support for reconsidering strictly categorical definitions. The present proposal shares the gradualist motivation of these investigations but differs in the principle used to organize the comparison. Rather than characterizing vitality primarily through the simultaneous presence or absence of several partially independent properties, it investigates the extent to which these properties contribute to the reproductive potential of a species within a context. Thus, metabolism, genetic information, structural organization, responsiveness and adaptive behavior may be interpreted as different mechanisms that contribute to reproductive potential. The possibility that these properties can be integrated into a common quantitative characterization is an intriguing open research question.

(Ruiz-Mirazo et al. 2004, 2010) propose a universal definition of life based on the complementary requirements of autonomy and open-ended evolution. Autonomy characterizes the organization of individual living systems, whereas open-ended evolution concerns the collective and historical processes through which populations generate new forms of organization. This distinction anticipates an essential element of the present framework: the properties necessary for understanding living phenomena need not all be attributable to the same individual entity. The main difference concerns the theoretical status of autonomy. In the framework of Ruiz-Mirazo et al., autonomy constitutes a fundamental requirement of life. In the present proposal, autonomy is regarded as a factor that can influence reproductive potential, but not as a necessary condition for attributing vitality to a species. A species whose reproductive mechanisms depend substantially on other entities may still possess reproductive potential. The degree to which such dependencies increase or restrict vitality depends on the reliability, flexibility and persistence of the mechanisms involved.

In (Chodasewicz 2014), the investigation of the relationship between evolution, reproduction and the definition of life emphasizes that evolutionary capacities are primarily collective characteristics and cannot necessarily be attributed to each individual organism. The present work extends this collective interpretation in several directions. First, the concept of species is generalized well beyond conventional biological taxonomy. Second, reproductive processes are not required to involve direct ancestry between entities belonging to the same species. Third, the collective reproductive capacity is used as the basis of a gradual characterization of vitality. Finally, the strategies through which this reproductive capacity is maintained or enhanced are interpreted as manifestations of intelligence.

(Dupré and O'Malley 2009) introduce a complementary perspective by locating life at the intersection of lineage formation and metabolism. The present proposal similarly recognizes that the processes supporting reproduction may extend beyond the boundaries of individual entities and species. It differs, however, by not introducing metabolic integration as an independent universal requirement.

(Godfrey-Smith 2009) distinguishes between simple, collective and scaffolded reproduction. The concept of scaffolded reproduction is particularly relevant to the present proposal because it recognizes reproductive processes that depend on mechanisms and structures external to the reproducing entity. Viruses and chromosomes provide biological examples in which essential components of the reproductive process are supplied by other systems. The present work extends the consequences of this distinction by considering reproductive processes in which the production of new entities may depend predominantly on external agents or structures. The automobile example introduced in Section 3 is intended to explore this extension. Nevertheless, the functions performed by existing automobiles may contribute to the economic and technological conditions that lead to the production of subsequent automobiles. The reproductive process can therefore involve a feedback relationship between the existence and functionality of existing entities and the conditions supporting the generation of new entities.

The generalization of reproduction proposed in the present work is particularly closely related to the contributions of Charbonneau (2014) and Veigl et al. (2022). These approaches challenge the necessity of continuous parent–offspring lineages for evolutionary and hereditary phenomena, emphasizing instead the processes through which populations generate new entities and particular traits are recurrently reconstructed. The present framework extends this perspective beyond the conditions required for Darwinian evolution and biological heredity. Its primary object of investigation is the reproductive potential of a generalized species within a context, independently of whether the generation of new entities involves genetic inheritance, direct ancestry or autonomous reproductive mechanisms. The proposed degree of vitality seeks to characterize the potential underlying such processes, while intelligence is interpreted through the strategies and mechanisms that maintain or enhance this potential. A significant consequence of this extension concerns the definition of species itself. Biological species are ordinarily characterized through evolutionary, genetic, reproductive or ecological relationships. In the present work, the term species has a much more general meaning: this generalization allows the consideration of artificial systems, computational entities and abstract or physical structures. However, the mere possibility of identifying a collection of similar objects does not demonstrate that the collection possesses substantial vitality. The processes responsible for the appearance of additional entities must also be examined.

The theory of autopoiesis developed by (Maturana and Varela 1980), and subsequently elaborated in the context of cognition by (Thompson 2007), characterizes living systems through networks of processes that continuously produce and maintain their own organization.

Autopoiesis concerns the production and maintenance of the organization of an individual system. The degree of vitality proposed here concerns the reproductive potential of a species within a context. These two phenomena are related but are not equivalent, since a species may exhibit considerable reproductive potential even when its individual entities depend substantially on external mechanisms.

Evolutionary fitness constitutes one of the most important existing quantitative concepts with which the proposed degree of vitality must be compared. As discussed by Orr (2009), fitness characterizes reproductive performance under specified conditions and may be defined with reference to individuals, genotypes or other biological units. The degree of vitality clearly shares with evolutionary fitness an emphasis on reproductive outcomes and their environmental dependence but is introduced as a more general concept applicable to different kinds of species and reproductive mechanisms, including those that do not necessarily involve genetic inheritance. Whether the degree of vitality can ultimately be represented through generalized fitness measures, or whether additional quantities are necessary, remains to be determined and constitutes a possible objective for future developments of the theory.

Bartlett and Wong (2020) introduce the concept of lyfe to characterize a generalized living state through four fundamental processes: dissipation, autocatalysis, homeostasis and learning. This contribution represents one precedent to the substrate-independent interpretation developed here. Both approaches reject the assumption that the particular biochemical properties of terrestrial life necessarily characterize all possible living systems. However, whereas Bartlett and Wong identify four fundamental processes as constitutive of lyfe, the present proposal investigates these processes in terms of their contribution to reproductive potential.

Assembly Theory, developed by (Sharma et al. 2023), provides a different strategy for investigating the emergence of selection and evolutionary organization in physical systems. Its emphasis on construction histories, assembly complexity and the abundance of structurally complex objects is particularly relevant to substrate-independent investigations of life. The experimental work of (Marshall et al. 2021) illustrates how assembly-based approaches may contribute to the identification of molecular biosignatures. Assembly Theory and the present proposal share an interest in the generation of multiple entities and in distinguishing structured reproductive or selective processes from ordinary physical production. Their fundamental objects of investigation, however, differ. Assembly-based approaches examine the construction histories and abundance of objects as evidence of historical processes of selection. The proposed degree of vitality concerns the potential of a species to generate, maintain and propagate its entities within a context.

(Stepney 2025) examines the requirements for originating and characterizing virtual artificial life, distinguishing abstract requirements from their designs and implementation mechanisms. The proposed framework seeks to characterize the function of reproductive and adaptive processes independently of their particular implementation. Artificial life and synthetic biology therefore provide possible experimental environments in which the concepts developed in this work can be investigated without requiring an immediate universal quantitative formulation.

Regarding intelligence, the Technological Approach to Mind Everywhere developed in (Levin 2022) represents one contemporary precedent to the present conception of intelligence. TAME adopts a continuous and substrate-independent approach to agency and cognition, investigating the capacities of diverse systems to solve problems and achieve goals in physiological, morphological, behavioral and other spaces. Both frameworks recognize that intelligence may emerge across different substrates and levels of organization and that its manifestations need not resemble human cognitive activity. The principal difference concerns the functional reference used to characterize intelligence: TAME investigates the competencies of entities in navigating different problem spaces and pursuing goals, while the present framework introduces the reproductive potential of a species as a unifying functional reference through which such competencies may be investigated.

McMillen and Levin (2024) further develop the interpretation of collective intelligence across biological scales. Their approach demonstrates how interacting components can generate functional competencies at levels of organization different from those of the individual components. This perspective is closely related to the collective interpretation developed here.

The proposition that life and cognition are intrinsically connected has an extensive theoretical history. (Maturana and Varela 1980) establish a fundamental relationship between living organization and cognition through the concept of autopoiesis. (Thompson 2007) further investigates the continuity between life and mind within the enactive approach. (Di Paolo 2005) develops the concept of adaptivity, emphasizing the capacity of living systems to regulate their interactions with the environment in relation to their conditions of viability. The strong life–mind continuity thesis investigated by (Kirchhoff and Froese 2017) represents a particularly important precedent. This thesis interprets the relationship between life and cognition as fundamental rather than merely contingent. (Brennan and Lo 2012) provide one of the closest precedents to the central interpretation of intelligence proposed in the present work. Their evolutionary model characterizes intelligence through the relationship between individual behavior and reproductive success. In this approach, behavior can be considered intelligent when it increases the probability of reproductive success, without requiring the presence of advanced cognitive abilities. The conceptual overlap with the present proposal is substantial. The present framework extends this interpretation in several directions. First, the primary reference of intelligence is the species, rather than exclusively the individual and its genetic reproductive success. Second, mechanisms contributing to reproductive potential may be implemented collectively or externally to individual entities. Third, reproduction is generalized beyond genetic and biological inheritance, allowing the consideration of artificial, physical and abstract entities. Fourth, intelligence is characterized in relation not only to reproductive outcomes under existing conditions, but also to the capacity to maintain or extend reproductive potential across changing contexts. Finally, the present work proposes that vitality and intelligence are complementary manifestations of the same underlying reproductive organization.

The approaches developed by Bartlett and Wong (2020), Walker and Davies (2013), and Marshall et al. (2021) investigate different strategies for recognizing unfamiliar manifestations of life without relying exclusively on conventional terrestrial biochemical properties. The present proposal complements these approaches by emphasizing the temporal and contextual dimensions of reproductive phenomena. An isolated observation may reveal little about the reproductive potential of a system. The detection of unfamiliar forms of vitality may require repeated observations, the identification of persistent classes of entities and the investigation of causal relationships responsible for their generation. Furthermore, the relevant processes may operate across temporal and spatial scales substantially different from those characteristic of terrestrial organisms.

## 5.1 Original contributions of the proposed framework

The preceding considerations demonstrate that many of the principles underlying the present work have important precedents in scientific literature. The intended originality of the proposal lies primarily in the generalization of the underlying principles, allowing existing theoretical perspectives to be integrated into a unified conceptual framework while substantially broadening the scope of scientific investigation.

The contribution of the proposed framework to theoretical biology concerns primarily the characterization of reproductive organization independently of a predetermined level of biological individuality. By explicitly relating reproductive potential to the entities considered, the species through which their common characteristics are identified, and the context in which reproductive processes occur, the framework provides a common conceptual basis for investigating systems characterized by different degrees of autonomy, collective organization and environmental dependence. Its further contribution consists in relating these reproductive phenomena to a functional interpretation of intelligence. More specifically, the present work introduces the following combination of principles.

- **The entity-species-context reference framework.** Vitality and intelligence are characterized with explicit reference to the entities under investigation, the species through which their common properties are identified, and the environmental/temporal context within which their reproductive dynamics occur.
- **The degree of vitality as a species-level property.** Life is investigated through the reproductive potential of a species rather than exclusively through the intrinsic properties or reproductive autonomy of individual entities.
- **The generalization of the concept of species.** The framework is not restricted to biological populations or genetically related entities. It allows the investigation of reproductive dynamics across biological, technological, computational and other systems.
- **The inclusion of externally mediated and distributed reproductive processes.** Direct parenthood and individual reproductive autonomy are not imposed as universal requirements. The mechanisms responsible for reproduction may extend beyond individual entities and species.

- **The functional interpretation of intelligence through reproductive potential.** Intelligence is characterized through the mechanisms and strategies by which reproductive potential is realized, maintained or enhanced within a context.
- **The conceptual unification of vitality and intelligence.** Life and intelligence are interpreted as two complementary aspects of the same underlying reproductive and adaptive organization.

The proposed unification between life and intelligence should be understood in relation to these principles. Vitality characterizes the reproductive potential of a species, whereas intelligence characterizes the functional mechanisms through which this potential is expressed and developed. These are distinguishable aspects of the same phenomenon, rather than necessarily interchangeable descriptions of every individual process. The present work should be regarded as a foundational conceptual investigation rather than a completed theory of life and intelligence. Its principal objective is to identify the objects, relationships and levels of organization that a more general characterization of reproductive potential should address. Introducing a numerical formulation before establishing these conceptual foundations could lead to the premature selection of variables, contextual assumptions and aggregation criteria whose scientific relevance has not yet been demonstrated. In particular, reproductive rate, persistence, adaptability, autonomy and environmental expansion may represent different and potentially conflicting aspects of vitality. Their relationship should be investigated before attempting to combine them into a universal numerical representation.

The absence of a numerical formulation does not eliminate the possibility of empirical investigation. Qualitative comparisons, controlled perturbations, comparative studies of reproductive systems and the investigation of causal mechanisms can contribute to establishing the conditions under which subsequent formalization becomes meaningful. The proposed framework therefore does not seek to replace existing theories of evolutionary fitness, biological organization, autopoiesis, cognition or artificial life. It seeks to establish a common conceptual perspective through which these phenomena may be investigated in relation to reproductive potential.

## 5.2 Conceptual challenges and open questions

One possible criticism concerns the generality of the proposed framework. If reproduction can be attributed to biological organisms, automobiles, computational entities, cities and celestial structures, it may appear that the definition of life becomes excessively inclusive and consequently loses its explanatory significance. This objection would be particularly compelling if the present work attempted to classify all such entities as living in the same conventional biological sense. However, the objective of the framework is precisely to reconsider the categorical distinction between living and non-living systems and to investigate the differences among their reproductive and adaptive capacities. Non-zero reproductive potential need not be exclusive to systems conventionally regarded as living. Ordinary physical processes may also generate further entities belonging to identifiable species. The explanatory objective of the framework is therefore not merely to establish the presence of reproductive potential, but to investigate its organization, persistence, dependencies, robustness and capacity for maintenance or enhancement.

A fundamental consideration concerns the distinction between genuine reproduction and the repeated generation of similar entities. For example, crystals, flames, celestial bodies and manufactured objects may appear repeatedly without exhibiting the reproductive mechanisms characteristic of biological organisms. The mere observation of multiple similar entities is therefore insufficient to establish the existence of a reproductive process in a biologically or functionally significant sense. It is necessary to investigate the processes responsible for their generation and the conditions under which subsequent entities appear. Consider two systems in which similar entities are repeatedly produced. In the first system, their generation results entirely from independent external processes and is unaffected by the existence of previous entities. In the second, existing entities contribute, directly or indirectly, to the generation of subsequent entities or to the maintenance of the conditions necessary for their production. Although both systems exhibit repeated production, their reproductive organizations are substantially different. The present framework allows such differences to be investigated without imposing conventional biological parenthood as a universal requirement. The absence of a direct relationship between individual parents and offspring does not exclude reproductive organization. However, the absence of any causal continuity or feedback between successive generations would substantially weaken the interpretation of the observed process as reproduction.

Automobiles provide an intentionally controversial example because their generation depends on external manufacturing processes. A possible objection is that automobiles do not reproduce: rather, human beings produce automobiles. The present framework asks whether the functions performed by automobiles contribute to maintaining the conditions responsible for the production of subsequent automobiles. The demand for transportation, the existence of industrial infrastructures, the modification of social organization and the development of technological knowledge may constitute mechanisms through which *the existence* of automobiles influences their future production. In this interpretation, the reproductive process is distributed across a coupled technological and social system.

No known terrestrial organism is completely independent of its environment. Organisms require energy, material resources and appropriate physical conditions. Many species also depend on other living organisms for essential functions. The present work investigates the relevance of the reproductive potential without treating any single form of autonomy as a universal categorical criterion.

The considerable overlap between vitality and evolutionary fitness represents an important challenge to the originality of the present proposal. Both concepts concern reproduction, environmental dependence and the consequences of adaptive characteristics. The distinction lies in the extension of reproductive potential beyond conventional biological inheritance, its explicit association with generalized species and its integration with the functional interpretation of intelligence. Nevertheless, it remains possible that sufficiently generalized concepts of fitness could account for many or all of the phenomena investigated here. The relationship should therefore be established through future comparative and theoretical investigations rather than resolved exclusively through terminology.

According to the proposed interpretation, even relatively simple mechanisms contributing to reproduction may represent elementary manifestations of intelligence. This consequence is intentional. However, the attribution of intelligence in this functional sense does not imply that the corresponding entities possess reasoning, understanding, consciousness, intentionality or learning. Furthermore, it is necessary to distinguish reproductive events arising from favorable external circumstances from mechanisms through which a system maintains or increases the probability of reproduction. A species may exhibit substantial realized reproduction during a period of exceptionally favorable environmental conditions without possessing a corresponding capacity to maintain reproduction when those conditions change. The proposed concept of intelligence concerns the functional organization through which reproductive potential is realized, rather than merely the observation that numerous entities have been generated.

The proposed framework introduces the concept of degree of vitality without providing a quantitative procedure for comparing all possible species. A possible objection is that this prevents the concept from constituting a genuine measure. This objection is justified if the term measure is understood in a strictly numerical sense. No such measure is established in the present work. The term degree is used to express the hypothesis that vitality admits gradual characterization. In many situations, comparisons are possible. However, comparisons among systems characterized by different reproductive rates, persistence, resource requirements, adaptability and environmental dependencies are considerably more difficult. In such cases, a universal ranking cannot be assumed. The absence of a total ordering does not exclude meaningful comparisons within specified contexts. It may instead indicate that vitality must initially be investigated through several complementary dimensions. Whether these dimensions can ultimately be integrated into a single quantity or meaningful indices, remains an open problem.

# 6. CONCLUSIONS AND FURTHER DEVELOPMENTS

This work introduces a unified theoretical framework for investigating reproductive potential, vitality and intelligence within a common conceptual structure. The framework characterizes life through the potential of a species to reproduce its entities within a specified context, and intelligence through the mechanisms and strategies by which this potential is realized, maintained or enhanced. These mechanisms may involve individual entities, collective interactions, different species and mechanisms situated within the context. Reproductive autonomy, adaptability, persistence and environmental dependence can consequently be investigated as characteristics of reproductive organization rather than as predetermined categorical criteria for the recognition of life.

The framework provides a conceptual basis for addressing several interconnected problems in theoretical biology, including the relationship between individual and collective reproduction, the characterization of reproductive potential across different environmental conditions, and the functional significance of adaptive and cognitive mechanisms at different levels of organization. Its substrate-independent character also allows analogous questions to be investigated in synthetic, computational and other physical systems. The concept of degree of vitality expresses the possibility of characterizing reproductive potential gradually rather than exclusively through a binary distinction between living and non-living systems. The present investigation does not establish a universal numerical measure of vitality.

Future developments should therefore address the operational characterization of these aspects, the investigation of causal relationships underlying reproductive organization, and the comparative analysis of systems exhibiting different forms of reproduction and adaptation. Experimental evolution, microbiology, synthetic biology and artificial life provide relevant research contexts in which the concepts introduced here may be investigated. Such investigations may contribute to identifying the variables, relationships and assumptions necessary for subsequent quantitative developments.

The proposed framework is not intended to replace existing theories of evolutionary fitness, biological organization or cognition. Rather, it seeks to establish a common theoretical perspective through which these phenomena can be investigated in relation to reproductive potential.

Beyond its biological applications, the framework has implications for the characterization of life, the investigation of unfamiliar reproductive systems, and the philosophical understanding of life and intelligence.

# Declaration on the use of generative AI

Generative AI tools were used during the preparation of this manuscript to assist with linguistic and stylistic revision, the organization and clarity of the exposition, the critical examination of its conceptual arguments and internal consistency. All AI-generated suggestions were critically evaluated by the author and incorporated only where deemed appropriate. The author is responsible for the final content of the manuscript.